\documentclass[
    aps,prd,reprint,nofootinbib,superscriptaddress,
    amsmath,amssymb,floatfix
]{revtex4-2}

\usepackage[T1]{fontenc}
\usepackage{lmodern}
\usepackage{bm}
\usepackage{mathtools}
\usepackage{microtype}
\usepackage{booktabs}
\usepackage{xurl}
\usepackage{hyperref}
\usepackage{orcidlink}

\usepackage{graphicx}
\usepackage{xcolor}
\newcounter{theorem}

\hypersetup{
    colorlinks=true,
    linkcolor=blue,
    citecolor=red,
    urlcolor=blue,
    pdftitle={Exact spectral thresholds for a nonminimally coupled scalar on a Schwarzschild thin-shell wormhole},
    bookmarksopen=true,
    bookmarksnumbered=true,
    pdfstartview=FitH
}

\allowdisplaybreaks[2]

\begin{document}

\title{Exact Spectral Thresholds for a Nonminimally Coupled Scalar on a Schwarzschild Thin-Shell Wormhole}

\author{Abdullah Guvendi\orcidlink{0000-0003-0564-9899}}
\email{abdullah.guvendi@erzurum.edu.tr}
\affiliation{Department of Basic Sciences, Erzurum Technical University, 25050 Erzurum, T\"urkiye}

\author{Claudio Furtado\orcidlink{0000-0002-3455-4285}}
\email{furtado@fisica.ufpb.br }
\affiliation{Departamento de Física, Universidade Federal da Paraíba, Caixa Postal 5008, João Pessoa, Paraíba, 58051-970, Brazil}

\author{Omar Mustafa\orcidlink{0000-0001-6664-3859}}
\email{omar.mustafa@emu.edu.tr}
\affiliation{Department of Physics, Eastern Mediterranean University, 99628, G. Magusa, north Cyprus, Mersin 10 - Türkiye}

\author{Hassan Hassanabadi\orcidlink{0000-0001-7487-6898}}
\email{hha1349@gmail.com }
\affiliation{Physics Department, California State University, Fresno, CA 93740, USA}
\affiliation{Department of Physics, Faculty of Science, University of Hradec Králové, Rokitanského 62, 500 03 Hradec Králové, Czechia}

\author{Semra Gurtas Dogan\orcidlink{0000-0001-7345-3287}}
\email{semragurtasdogan@hakkari.edu.tr}
\affiliation{Department of Medical Imaging Techniques, Hakkari University, 30000 Hakkari, T\"urkiye}

\author{Abdelghani Errehymy\orcidlink{0000-0002-0253-3578}}
\email{abdelghani.errehymy@gmail.com (Corresponding Author)}
\affiliation{Institute for Advanced Studies, New Uzbekistan University, Movarounnahr str. 1, Tashkent 100000, Uzbekistan}
\affiliation{Astrophysics Research Centre, School of Mathematics, Statistics and Computer Science, University of KwaZulu-Natal, Private Bag X54001, Durban 4000, South Africa}
\affiliation{Jadara Research Center, Jadara University, Irbid 21110, Jordan}
\affiliation{Center for Theoretical Physics, Khazar University, 41 Mehseti Str., Baku AZ1096, Azerbaijan}

\begin{abstract}
We establish an exact spectral framework for a massless, nonminimally coupled scalar field on a reflection-symmetric Schwarzschild thin-shell wormhole, retaining both the distributional curvature and the geometric point interaction generated by the throat. The radial dynamics is governed by a self-adjoint Schr\"odinger operator whose zero-energy solution yields the critical coupling
$\zeta_\ell^{\rm crit}(A)=-\frac{A(A-2)}{4A-6}\frac{Q_\ell'(A-1)}{Q_\ell(A-1)}$.
A positive-solution argument proves that each angular sector has no negative eigenvalue at or below its threshold and exactly one above it. The s-wave threshold is a resonance, whereas higher-multipole thresholds are normalizable states; the thresholds increase strictly with $\ell$, making the s-wave criterion decisive for full-field stability and leaving only finitely many unstable modes at fixed coupling. Minimally and negatively coupled fields are stable for every allowed throat radius. Finite-energy growth rates are obtained by independent numerical matching. With a positive quartic self-interaction, the s-wave evolutions exhibit saturation toward static profiles with a logarithmically decaying far-field tail. A near-threshold projection gives conditional square-root scaling, while a positive-supersolution argument excludes negative spectrum about positive scalarized profiles. All results concern test-field dynamics on a prescribed background, not shell or gravitational stability.
\end{abstract}

\maketitle

\section{Introduction}\label{sec:1}

Traversable wormholes provide a setting in which spacetime geometry, localized sources, and field propagation can be studied together. Thin-shell constructions realize such geometries by joining two spacetime regions across a timelike hypersurface, with the shell stress tensor determined by the junction conditions \cite{MorrisThorneYurtsever1988,Visser1989NPB,Israel1966}. The Schwarzschild thin-shell wormhole is a particularly clean model: each exterior is vacuum, while the nontrivial junction structure is confined to the throat. Its geometric and gravitational context is well established \cite{VisserBook,PoissonToolkit,WaldGR}.

Stability questions in these systems must be distinguished according to the degrees of freedom being perturbed. Much of the thin-shell literature concerns the motion of the throat and the response of its surface stresses, using linearized junction conditions or related dynamical methods \cite{PoissonVisser1995,EiroaSimeone2007,Eiroa2008,Lobo2004,Amirabi2019,RippentropBeraIshak2025}. Here the shell geometry is prescribed, and the question instead concerns the evolution of a test scalar field. A growing field mode is therefore not, by itself, evidence for an instability of the shell matter or of the coupled gravitational system.

Curvature-coupled scalar fields are natural probes of localized geometric structure \cite{guvendi2026exact}. Their covariant formulation and nonminimal interactions are standard in quantum field theory in curved spacetime and scalar--tensor models \cite{BirrellDavies1982,Faraoni1996}. Related questions have been considered in black-hole no-hair studies \cite{Bekenstein1995,MayoBekenstein1996} and in thin-shell settings involving charged shells, scalar self-force, and other perturbative sectors \cite{SantiagoEtAl2016,TomasiniRubinDeCelisSimeone2018,YangXiaMiao2025,Kaminaga2026}. These works motivate a careful treatment of the field equation at a junction, where distributional curvature and the regular bulk geometry must be handled consistently.

For the Schwarzschild thin-shell wormhole, the scalar-field problem has a useful spectral formulation, but the junction requires particular care. The curvature coupling is supported at the shell, while the standard radial rescaling also probes the nonsmooth areal-radius function. The resulting point-interaction problem calls for a specified operator domain and matching prescription. Its zero-frequency sector is amenable to special-function methods, whereas finite-energy modes require a separate boundary-value calculation. The mathematical tools relevant to these tasks include one-dimensional point-interaction theory, self-adjoint spectral analysis, and positive-solution methods \cite{Albeverio2005,AlbeverioKurasov2000,ReedSimonIV,Teschl2014,Buccheri2022}.

This work develops a fixed-background spectral analysis of a massless, nonminimally coupled scalar on the reflection-symmetric Schwarzschild thin-shell wormhole. We state the curvature and junction conventions, formulate the radial operator and its domain, and investigate both the zero-frequency threshold problem and the finite-energy matching problem. Numerical calculations are used as independent checks of the latter. The analysis is restricted throughout to a test field; no shell equation of state, matter perturbation, or gravitational backreaction is assumed.

The remainder of the paper is organized as follows. Section~\ref{sec:2} introduces the two-ended Schwarzschild geometry and the signed tortoise coordinate, while Sec.~\ref{sec:3} establishes the distributional curvature associated with the throat. Section~\ref{sec:4} derives the scalar-field radial equation and identifies the resulting Schr\"odinger operator; its self-adjoint realization and essential spectrum are then examined in Sec.~\ref{sec:5}. Section~\ref{sec:6} determines the exact zero-energy solution and the angular-sector threshold coupling, and Sec.~\ref{sec:7} classifies the threshold states and proves the negative-spectrum result; its last part draws the physical consequences for the full field, including the minimally and conformally coupled cases. The finite-energy matching problem and the associated time evolution are treated in Sec.~\ref{sec:8}, followed by the nonlinear saturation with a quartic self-interaction in Sec.~\ref{sec:nl}, before Sec.~\ref{sec:10} summarizes the conclusions and delineates the scope of the fixed-background analysis. The nonlinear section distinguishes the analytically controlled near-threshold projection from the finite-domain numerical evidence.

\section{Joined geometry and tortoise coordinate}\label{sec:2}

The construction begins by specifying how the two Schwarzschild exteriors are joined and by choosing a global radial coordinate that treats the two asymptotic ends on equal footing. This coordinate description will also make the throat's nonsmooth geometry explicit in the reduced wave problem.

We work in units $G=c=\hbar =1$, use signature $(-+++)$, and take $M>0$.
The two exterior regions are copies of the Schwarzschild vacuum solution
\cite{WaldGR,PoissonToolkit}, with
\begin{equation}
 f(r)=1-\frac{2M}{r},\qquad r\geq a>2M,
 \label{eq:2:1}
\end{equation}
joined at their inner boundaries to form a reflection-symmetric,
two-ended thin-shell wormhole \cite{MorrisThorneYurtsever1988,Visser1989NPB}.
The throat is timelike because ${f}_{a}\equiv f(a)>0$, and its induced metric is
$d{s}_{\Sigma }^{2}=-{f}_{a}d{t}^{2}+{a}^{2}d{\Omega }_{2}^{2}$.

Let $l$ be signed proper distance from the shell, with $l=0$ at the
throat. Reflection symmetry gives $r(-l)=r(l)$, and the one-sided
derivatives have opposite signs. The signed tortoise coordinate $x$ is
defined by
\begin{equation}
 \frac{dx}{dl}=\frac{1}{\sqrt{f(r(l))}},\qquad x(0)=0.
 \label{eq:2:5}
\end{equation}
It is globally increasing, and the joined metric takes the form
\begin{equation}
\begin{aligned}
 ds^2&=f(r(x))(-dt^2+dx^2)+r^2(x)d\Omega_2^2,\\
 \frac{dr}{dx}&=\operatorname{sgn}(x)f(r).
 \end{aligned}
 \label{eq:2:6}
\end{equation}
On the right exterior the exact coordinate relation is
\begin{equation}
 x=r-a+2M\ln\!\left(\frac{r-2M}{a-2M}\right),\qquad r\geq a,
 \label{eq:2:7}
\end{equation}
and the left exterior follows by reflection. Thus $x\in\mathbb R$ and
the two asymptotically flat ends correspond to $x\rightarrow \pm \infty$.

The areal radius is continuous but has a cusp at the throat. Since
$[{r}_{x}{]}_{0}=2{f}_{a}$, its distributional second derivative is
\begin{equation}
 r_{xx}=f(r)f'(r)+2f_a\delta(x).
 \label{eq:2:8}
\end{equation}
This geometric contribution is retained in the reduced operator and is
independent of the nonminimal coupling.

\section{Distributional curvature at the throat}\label{sec:3}

The junction is not a regular vacuum point: its localized curvature must be defined distributionally, with signs fixed consistently by the curvature and extrinsic-curvature conventions. We therefore establish those conventions before evaluating the singular curvature carried by the throat.

We adopt the Riemann-tensor convention
\begin{equation}
\begin{aligned}
 R^{\rho}{}_{\sigma\mu\nu}
 ={}&\partial_\mu\Gamma^{\rho}_{\nu\sigma}
 -\partial_\nu\Gamma^{\rho}_{\mu\sigma}+\Gamma^{\rho}_{\mu\lambda}\Gamma^{\lambda}_{\nu\sigma}
 -\Gamma^{\rho}_{\nu\lambda}\Gamma^{\lambda}_{\mu\sigma},\\
 R_{\sigma\nu}={}&R^{\rho}{}_{\sigma\rho\nu}.
 \end{aligned}
 \label{eq:3:0}
\end{equation}
With the unit normal directed along increasing $l$ and
$K_{ab}=\tfrac12\partial_l h_{ab}$, the singular Ricci scalar is
\begin{equation}
 R_{\rm sing}=-2[K]\delta(l),\qquad
 [K]=\frac{f'_a}{\sqrt{f_a}}+\frac{4\sqrt{f_a}}{a},
 \label{eq:3:1}
\end{equation}
where $f{'}_{a}=2M/{a}^{2}$ and $[K]=K({0}^{+})-K({0}^{-})$. Converting the shell
distribution with the local Jacobian $\delta (l)=\delta (x)/\sqrt{{f}_{a}}$
gives, in the signed tortoise coordinate, the result relevant to the
wave equation:
\begin{equation}
 fR=-2S_a\delta(x),\qquad
 S_a\equiv f'_a+\frac{4f_a}{a}>0.
 \label{eq:3:6}
\end{equation}
There is no regular Ricci-scalar contribution in either open exterior.
The nonzero curvature is entirely supported at the junction, as expected
for a thin shell \cite{Israel1966,PoissonToolkit}.
The step-by-step computation of $[K]$ and the conversion to the tortoise coordinate are given in Eqs.~(S7)--(S13) of the Supplemental Material (SM).

{
The coefficient $S_a$ has a direct meaning in terms of the shell matter. With the normal and jump conventions used above, the Lanczos--Israel equations read $S_{ab}=-(8\pi)^{-1}([K_{ab}]-[K]h_{ab})$ \cite{Israel1966,PoissonToolkit}. Using $[K^t{}_t]=f'_a/\sqrt{f_a}$ and $[K^\theta{}_\theta]=2\sqrt{f_a}/a$, they give the surface energy density $\sigma=-S^t{}_t$ and surface pressure $p=S^\theta{}_\theta$,
\begin{equation}
 \sigma=-\frac{\sqrt{f_a}}{2\pi a},\qquad
 p=\frac{1-M/a}{4\pi a\sqrt{f_a}},
 \label{eq:3:7}
\end{equation}
which are the familiar static values for the Schwarzschild thin-shell wormhole \cite{Visser1989NPB,PoissonVisser1995}. The trace is $S^a{}_a=-\sigma+2p=[K]/(4\pi)$, so Eq.~\eqref{eq:3:1} is simply $R_{\rm sing}=-8\pi S^a{}_a\,\delta(l)$, the trace of the Einstein equations for a surface layer. Hence
\begin{equation}
 S_a=\sqrt{f_a}\,[K]=4\pi\sqrt{f_a}\,(2p-\sigma).
 \label{eq:3:8}
\end{equation}
The positivity of $S_a$ thus reflects the negative surface energy density and positive tangential pressure needed to hold the throat open, and the nonminimal coupling sees the shell matter only through the trace of its stress tensor.
\par}

\section{Scalar field and exact radial operator}\label{sec:4}

With the geometric distribution fixed, we now formulate the field dynamics and reduce it to a radial problem. The field rescaling is especially important here because it converts the cusp of the areal radius into a localized contribution to the effective radial interaction.

We consider a real, massless test scalar with nonminimal curvature
coupling,
\begin{equation}
 (\Box-\zeta R)\Phi=0,
 \label{eq:4:1}
\end{equation}
where $\zeta\in\mathbb R$ is dimensionless. This convention is fixed
together with the curvature convention in Sec.~\ref{sec:3}
\cite{BirrellDavies1982,Faraoni1996}. Separating variables according to
\begin{equation}
 \Phi=e^{-i\omega t}\frac{\psi_\ell(x)}{r(x)}
 Y_{\ell m}(\theta,\phi),\qquad
 \Delta_{S^2}Y_{\ell m}=-\ell(\ell+1)Y_{\ell m},
 \label{eq:4:3}
\end{equation}
and using the distributional curvature and cusp identities gives the
exact radial equation (the intermediate steps, including the rescaling identity that produces the term $r_{xx}/r$, are written out in Eqs.~(S14)--(S20) of the SM)
\begin{equation}
 -\psi_{\ell,xx}+
 \left(\frac{r_{xx}}{r}+\frac{f\ell(\ell+1)}{r^2}+\zeta fR\right)
 \psi_\ell=\omega^2\psi_\ell.
 \label{eq:4:5}
\end{equation}
It can be written as a one-dimensional Schr\"odinger operator,
\begin{equation}
 H_\ell=-\frac{d^2}{dx^2}
 +V_\ell^{\rm bulk}(x)+g_\zeta\delta(x),
 \qquad H_\ell\psi_\ell=\omega^2\psi_\ell,
 \label{eq:4:6}
\end{equation}
where
\begin{equation}
 V_\ell^{\rm bulk}(r)=
 f(r)\left[\frac{\ell(\ell+1)}{r^2}+\frac{2M}{r^3}\right],
 \label{eq:4:7}
\end{equation}
and
\begin{equation}
 g_\zeta=\frac{2f_a}{a}-2\zeta S_a.
 \label{eq:4:8}
\end{equation}
The two terms in ${g}_{\zeta }$ have distinct origins: $2{f}_{a}/a$ comes from
the cusp in the areal radius under the field rescaling, whereas
$-2\zeta {S}_{a}$ comes from the distributional Ricci scalar. Both are
required by the geometry and the chosen field equation. The bulk
potential is nonnegative for $r\geq a>2M$ and tends to zero at both
asymptotic ends. For the minimally coupled field the point interaction $g_0=2f_a/a$ is repulsive. A positive $\zeta$ makes it less repulsive, and $g_\zeta$ changes sign at $\zeta=f_a/(aS_a)=(A-2)/(4A-6)$, with $A=a/M$. An attractive shell term is necessary for a negative eigenvalue, because the remaining terms in the quadratic form introduced in Sec.~\ref{sec:5} are nonnegative. It is not sufficient, since the bulk potential is repulsive. This gives the elementary lower bound $\zeta_\ell^{\rm crit}\geq(A-2)/(4A-6)$ on the thresholds obtained in Sec.~\ref{sec:6}. Related shell-supported scalar interactions have been
studied in charged-shell and other thin-shell settings
\cite{SantiagoEtAl2016,TomasiniRubinDeCelisSimeone2018,YangXiaMiao2025,
Kaminaga2026}; the present problem is distinguished by its exact
fixed-$\ell$ spectral classification.

\section{Self-adjoint realization and essential spectrum}\label{sec:5}

A distributional radial potential is meaningful only together with its matching conditions and operator domain. We specify the corresponding self-adjoint realization before identifying the part of the spectrum fixed by the asymptotic geometry.

The radial Hilbert space is $L^2(\mathbb R,dx)$. The delta interaction imposes continuity of $\psi_\ell$ and the
derivative jump
\begin{equation}
 \psi_\ell(0^+)=\psi_\ell(0^-),\qquad
 [\psi_\ell']_0=g_\zeta\psi_\ell(0).
 \label{eq:5:1}
\end{equation}
Accordingly, the operator domain is
\begin{align}
 \mathcal D(H_\ell)=\{\psi\in&H^2((-\infty,0))\oplus H^2((0,\infty)):
 \nonumber\\[-2pt]
 &\psi(0^+)=\psi(0^-),\quad [\psi']_0=g_\zeta\psi(0)\}.
 \label{eq:5:2}
\end{align}
Equivalently, its closed, semibounded quadratic form is
\begin{equation}
\begin{aligned}
 q_{\ell,\zeta}[\psi]
 ={}&\int_{\mathbb R}\left(|\psi'|^2+
 V_\ell^{\rm bulk}|\psi|^2\right)dx\\
 &+g_\zeta|\psi(0)|^2,\qquad
 \mathcal D(q_{\ell,\zeta})=H^1(\mathbb R).
 \end{aligned}
 \label{eq:5:3}
\end{equation}
The one-dimensional trace inequality makes the point evaluation
infinitesimally form-bounded relative to the kinetic term. The form
therefore defines a unique self-adjoint realization of the
point-interaction operator. This is the standard realization of a
one-dimensional delta interaction \cite{Albeverio2005,AlbeverioKurasov2000,
ReedSimonII,Kato1995,Teschl2014,Zettl2005}.

Since $V_\ell^{\rm bulk}$ is bounded and tends to zero at both ends,
it is a relatively compact perturbation of the free one-dimensional
Laplacian. The point interaction does not change the essential
spectrum, because the resolvents with and without the delta term differ by an operator of rank one \cite{Albeverio2005}. The trace estimate, the KLMN argument, the operator-domain characterization, and the invariance of the essential spectrum are proved in the SM, Sec. “Operator domain and essential spectrum.” Hence
\begin{equation}
 \sigma_{\rm ess}(H_\ell)=[0,\infty).
 \label{eq:5:4}
\end{equation}
The negative spectrum, if present, is therefore discrete. The operator
is invariant under $x\mapsto-x$; odd functions vanish at the throat
and have a nonnegative quadratic form because $V_\ell^{\rm bulk}\geq0$.
Any negative eigenvalue must consequently lie in the even sector.

\section{Exact zero-energy solution and threshold coupling}\label{sec:6}

The onset of an instability is encoded in the zero-energy problem, where the exterior equation becomes analytically tractable. The solution selected by the asymptotic boundary condition provides a direct route to the critical coupling without relying on a finite-energy approximation.

At zero energy, the exterior radial equation reduces, after writing
$\psi_{\ell,0}=r\Phi_\ell(r)$, to the Legendre equation with
$z=r/M-1>1$. The solution selected by the asymptotically decaying scalar profile is
\begin{equation}
 u_{\ell,0}(r)=rQ_\ell\!\left(\frac rM-1\right),
 \label{eq:6:4}
\end{equation}
where $Q_\ell$ is the Legendre function of the second kind
\cite{Price1972,ChandrasekharBook,AbramowitzStegun}. The Legendre reduction
and the derivative in Eq.~\eqref{eq:6:5} are derived in Supplemental
Eqs.~(S21)--(S25). For integer
$\ell\geq0$ and $z>1$, its standard integral representation gives
$Q_\ell(z)>0$ and $Q_\ell'(z)<0$.

The logarithmic derivative of this decaying solution at the throat is
\begin{equation}
 \frac{u_{\ell,0}'(0^+)}{u_{\ell,0}(0)}
 =f_a\left[\frac1a+
 \frac{Q_\ell'(z_a)}{M Q_\ell(z_a)}\right],
 \qquad z_a=\frac aM-1,
 \label{eq:6:5}
\end{equation}
where the prime on $Q_\ell$ denotes differentiation with respect to its
dimensionless argument. Imposing the even matching condition
$2u_{\ell,0}'(0^+)/u_{\ell,0}(0)=g_\zeta$ gives the exact
critical coupling
\begin{equation}
 \zeta_\ell^{\rm crit}(A)=
 -\frac{A(A-2)}{4A-6}
 \frac{Q_\ell'(A-1)}{Q_\ell(A-1)},
 \qquad A\equiv\frac aM>2.
 \label{eq:6:6}
\end{equation}
The equivalent dimensional expression is obtained by replacing the
prefactor with ${f}_{a}/(M{S}_{a})$. The geometric throat term cancels directly
between the zero-energy logarithmic derivative and the delta matching
condition. Positivity of the threshold follows from the signs of
$Q_\ell$ and $Q_\ell'$.
The threshold is dimensionless and depends only on $A$ and $\ell$.

The angular and throat-radius dependence of the exact threshold is displayed in Fig.~\ref{fig:1}(a), with each curve evaluated directly from Eq.~\eqref{eq:6:6}.

The controlled endpoint limits are
$\zeta_\ell^{\rm crit}=(\ell+1)/4+O(A^{-1})$ as $A\rightarrow \infty$,
and $\zeta_\ell^{\rm crit}\sim
[\ln(2/(A-2))]^{-1}$ as $A\downarrow 2$ at fixed $\ell$.
The latter endpoint is excluded from the static traversable construction.
Both limits, with their subleading terms, are derived in Eqs.~(S30)--(S35) of the SM. Since the large-$A$ correction is $+(\ell+1)/(8A)$ at leading order, the limit $(\ell+1)/4$ is approached from above.
Direct numerical evaluations of the exact threshold are provided
below; these values are not fitted instability thresholds and do not
imply global monotonicity in $A$ or $\ell$.
The threshold is not monotonic in $A$. A numerical scan of Eq.~\eqref{eq:6:6} finds a maximum of the s-wave threshold near $\zeta_0^{\rm crit}\simeq0.31068047$ at $A\simeq2.485949$, followed by a decrease toward $1/4$. The corresponding numerically located maxima for $\ell=1$ and $\ell=2$ are approximately $0.59961629$ at $A\simeq2.675208$ and $0.88833200$ at $A\simeq2.763445$. We do not claim an analytic proof that these are the unique global maxima; the exact stability criterion remains $\zeta>\zeta_\ell^{\rm crit}(A)$, and all statements about the number of crossings in $A$ below are numerical descriptions of the plotted threshold. In $\ell$, by contrast, the threshold is strictly increasing (Sec.~\ref{sec:7a}).

\begin{table}[t]
\caption{Critical coupling $\zeta_\ell^{\rm crit}$ as a function
of the dimensionless throat radius $A=a/M$.}
\label{tab:thresholds}
\begin{ruledtabular}
\begin{tabular}{c cccc}
$A$ & $\ell=0$ & $\ell=1$ & $\ell=2$ & $\ell=3$\\
\hline
2.01 & 0.184864 & 0.279454 & 0.362150 & 0.440220\\
2.10 & 0.273716 & 0.482048 & 0.681159 & 0.876957\\
2.50 & 0.310667 & 0.596515 & 0.878820 & 1.159916\\
3.00 & 0.303413 & 0.595060 & 0.885027 & 1.174427\\
5.00 & 0.279659 & 0.556906 & 0.833807 & 1.110594\\
10.0 & 0.263613 & 0.526789 & 0.789903 & 1.052996
\end{tabular}
\end{ruledtabular}
\end{table}

{
\emph{Thin-shell limit of the junction.} The point interaction $g_\zeta$ of Eq.~\eqref{eq:4:8} was derived with distributional identities. To check that it is the limit of a smooth shell, we replaced the cusp by $r_x=f(r)\tanh(x/\epsilon)$ in the metric $ds^2=f(r(x))(-dt^2+dx^2)+r^2d\Omega_2^2$, which tends to Eq.~\eqref{eq:2:6} as $\epsilon\to0$. The Ricci scalar of this regular metric,
\begin{equation}
 R=-\frac{(\ln f)_{xx}}{f}-\frac{4r_{xx}}{fr}-\frac{2r_x^2}{fr^2}+\frac{2}{r^2},
\end{equation}
has no delta distribution. For finite $\epsilon$, however, $\tanh(x/\epsilon)$ is not exactly $\operatorname{sgn}(x)$ at any finite nonzero $x$, so the metric is not exactly Schwarzschild outside a compact transition region. Rather, it approaches a Schwarzschild exterior exponentially as $|x|/\epsilon\to\infty$, and the residual curvature and metric corrections are exponentially small. We define the effective throat parameter $a_{\rm eff}$ by matching the asymptotic integration constant in the large-$x$ tortoise relation, $x=r-a_{\rm eff}+2M\ln[(r-2M)/(a_{\rm eff}-2M)]+O(e^{-2x/\epsilon})$. Thus a match at a finite $X$ is approximate and carries an exponentially small tail error in addition to the finite-$\epsilon$ regularization error. We integrated the even zero-energy solution from $x=0$ with $\psi'(0)=0$ and located the coupling at which the asymptotic solution has no component along the growing Schwarzschild solution $r\,P_\ell(r/M-1)$. For $\ell=0$ and $a\simeq3M$, the difference between this threshold and Eq.~\eqref{eq:6:6} evaluated at the same effective radius is $1.2\times10^{-2},\,5.7\times10^{-3},\,2.8\times10^{-3},\,1.4\times10^{-3},\,6.9\times10^{-4}$ for $\epsilon/M=0.4,\,0.2,\,0.1,\,0.05,\,0.025$. It halves with $\epsilon$, and Richardson extrapolation gives $-5\times10^{-6}$. For $\ell=1$ the difference falls from $7.1\times10^{-2}$ to $4.3\times10^{-3}$ over the same range, with extrapolated value $-2.5\times10^{-5}$. These data support convergence toward the distributional threshold as $\epsilon\to0$; because the finite-$X$ matching also neglects the exponentially small exterior tail, the quoted Richardson value should be understood as a numerical extrapolation with both regularization and endpoint systematics, not as an exact identity at finite $\epsilon$. The construction and the tables are given in the SM.
\par}

\section{Threshold normalizability and negative-spectrum theorem}\label{sec:7}

Knowing the critical coupling is not by itself sufficient to characterize the spectrum: one must also determine whether the threshold state is normalizable and whether additional negative eigenvalues can occur. We address both questions using the asymptotic behavior of the zero-energy solution and the quadratic form of the radial operator.

The large-radius behavior of the decaying zero-energy solution is
\begin{equation}
 u_{\ell,0}(r)\sim C_\ell r^{-\ell},\qquad C_\ell\neq0.
 \label{eq:7:1}
\end{equation} Since
$x\sim r$ at either asymptotic end, the threshold solution is not in
$L^2(\mathbb R)$ for $\ell=0$, but belongs to $L^2(\mathbb R)$ for
every $\ell\geq1$. The s-wave threshold is therefore a zero-energy
resonance, whereas the higher partial-wave thresholds are genuine
zero-energy eigenstates.

The negative-spectrum classification follows from the positive
zero-energy solution $u_{\ell,0}$. The ground-state transform gives,
for an even function $\psi=u_{\ell,0}v$,
\begin{equation}
 q_{\ell,\zeta}[\psi]
 =2\int_0^\infty u_{\ell,0}^2|v'|^2\,dx
 +2S_a(\zeta_\ell^{\rm crit}-\zeta)|\psi(0)|^2.
 \label{eq:7:4}
\end{equation}
The identity is first established on compactly supported functions and
extends to the form domain by density and continuity of the trace.
For odd functions, $\psi (0)=0$ and the form is nonnegative because
$V_\ell^{\rm bulk}\geq0$. The quadratic-form identity therefore
excludes negative spectrum whenever
$\zeta\leq\zeta_\ell^{\rm crit}$.

When $\zeta>\zeta_\ell^{\rm crit}$, the coefficient of the trace term
in the quadratic-form identity is strictly negative. For $\ell\geq1$, the
threshold solution itself is square integrable and gives a negative
form value. For $\ell=0$, a smooth large-radius cutoff produces an
${L}^{2}$ trial function for which the positive gradient contribution
vanishes as the cutoff radius increases, while the negative throat
term remains finite. Concretely, with $\psi_R(x)=\chi(|x|/R)\,u_{0,0}(|x|)$ for a fixed smooth $\chi$ equal to one on $[0,1]$ and zero on $[2,\infty)$, the gradient term in Eq.~\eqref{eq:7:4} is $O(R^{-1})$ because $u_{0,0}$ tends to a nonzero constant; the full argument is given in the SM following Eq.~(S40), and the ground-state transform itself in Eqs.~(S37)--(S39). Thus at least one negative eigenvalue exists in
every angular sector above threshold.

There cannot be two negative eigenvalues in a fixed $\ell$ sector:
any two-dimensional subspace contains a nonzero vector with zero
trace at the throat, and the quadratic form on that vector is
nonnegative. The min--max principle therefore bounds the dimension
of the negative spectral subspace by one. Combining this bound with
the existence argument proves the following result.

\par\medskip
\noindent\refstepcounter{theorem}\textbf{Theorem~\thetheorem (Negative-spectrum theorem).}\label{thm:negative-spectrum}
For each fixed integer $\ell\geq0$ and each $a>2M$, the operator
$H_\ell$ has no negative eigenvalues if
$\zeta\leq\zeta_\ell^{\rm crit}$ and exactly one negative radial
eigenvalue if $\zeta>\zeta_\ell^{\rm crit}$. At equality, the
zero-energy solution is a resonance for $\ell=0$ and a
square-integrable eigenfunction for $\ell\geq1$. The negative
eigenvalue lies in the even sector and has angular degeneracy
$2\ell+1$.

The instability regions in the $(A,\zeta )$ plane are summarized in Fig.~\ref{fig:1}(b). The normalized zero-energy profiles in Fig.~\ref{fig:1}(c) show the threshold solutions described by Eqs.~\eqref{eq:6:4} and \eqref{eq:7:1}.
\par\medskip

The theorem is exact within the fixed-background model and the
curvature convention stated in Sec.~\ref{sec:3}. It does not imply
monotonicity of the threshold in $a/M$ or $\ell$, and it does not
supply a closed-form expression for the finite-energy eigenvalue.
Monotonicity in $\ell$ does follow once Theorem~\ref{thm:negative-spectrum} is combined with a comparison of the quadratic forms for different $\ell$, as shown next.

\subsection{\texorpdfstring{Physical implications of the threshold}{Physical implications of the threshold}}\label{sec:7a}

{
\emph{Ordering in $\ell$.} For $\ell<\ell'$ and every $\psi\in H^1(\mathbb R)$, the forms in Eq.~\eqref{eq:5:3} differ only in the centrifugal term,
\begin{equation}
 q_{\ell',\zeta}[\psi]-q_{\ell,\zeta}[\psi]
 =\bigl[\ell'(\ell'+1)-\ell(\ell+1)\bigr]
 \int_{\mathbb R}\frac{f}{r^2}|\psi|^2\,dx\geq0 .
 \label{eq:7:5}
\end{equation}
By Theorem~\ref{thm:negative-spectrum}, and since $\sigma_{\rm ess}(H_\ell)=[0,\infty)$, $\zeta\leq\zeta_\ell^{\rm crit}$ is equivalent to $q_{\ell,\zeta}\geq0$. Equation~\eqref{eq:7:5} then gives $q_{\ell',\zeta}\geq0$, so $\zeta_\ell^{\rm crit}\leq\zeta_{\ell'}^{\rm crit}$. Equality is excluded: if both thresholds were equal to some $\zeta_*$, the square-integrable threshold state $u_{\ell',0}$ ($\ell'\geq1$) would satisfy $q_{\ell',\zeta_*}[u_{\ell',0}]=0$ by Eq.~\eqref{eq:7:4}, and Eq.~\eqref{eq:7:5} would give $q_{\ell,\zeta_*}[u_{\ell',0}]<0$, contradicting $q_{\ell,\zeta_*}\geq0$. Hence
\begin{equation}
 \zeta_0^{\rm crit}(A)<\zeta_1^{\rm crit}(A)<\zeta_2^{\rm crit}(A)<\cdots
 \qquad\text{for every }A>2,
 \label{eq:7:6}
\end{equation}
in agreement with every row of Table~\ref{tab:thresholds}. The s-wave is always the first sector to become unstable, and the full field $\Phi$, summed over all $(\ell,m)$, has no exponentially growing mode if and only if $\zeta\leq\zeta_0^{\rm crit}(A)$.

\emph{Number of growing modes.} At fixed $A$ the thresholds grow linearly in $\ell$. Writing $A-1=\cosh\xi$ and using the uniform large-degree form of $Q_\ell$, one finds $-Q_\ell'/Q_\ell\simeq(\ell+\tfrac12)/\sinh\xi$, so that
\begin{equation}
 \zeta_\ell^{\rm crit}(A)\simeq
 \Bigl(\ell+\frac12\Bigr)\frac{\sqrt{A(A-2)}}{4A-6},
 \qquad \ell\to\infty,
 \label{eq:7:7}
\end{equation}
as derived in Eqs.~(S46) and (S47) of the SM. The strict ordering in Eq.~\eqref{eq:7:6} follows from the quadratic-form comparison in Sec.~\ref{sec:7a}; the SM records the resulting finite-mode count and numerical threshold scans in Eqs.~(S48)--(S51). Direct evaluation of Eq.~\eqref{eq:6:6} confirms this; at $A=3$ the ratio of the exact threshold to Eq.~\eqref{eq:7:7} is $1.014$ for $\ell=40$ and $1.004$ for $\ell=150$. For $A\to\infty$ the slope tends to $1/4$, consistent with the limit $(\ell+1)/4$. Together with Eq.~\eqref{eq:7:6}, this means that for given $(\zeta,A)$ the unstable sectors are exactly $\ell=0,1,\ldots,L-1$, where $L$ is the number of thresholds lying below $\zeta$. Counting the angular degeneracy, the number of exponentially growing modes is $\sum_{\ell<L}(2\ell+1)=L^2$, which is finite. Since each $\zeta_\ell^{\rm crit}\to0$ as $A\downarrow2$, $L$ grows without bound at fixed $\zeta>0$ as the throat approaches $2M$.

\emph{Sign of the coupling.} Because $\zeta_\ell^{\rm crit}>0$ for all $\ell$ and $A$, the minimally coupled field ($\zeta=0$) and every field with $\zeta<0$ have no negative radial spectrum for any throat radius $a>2M$. The point interaction $g_0=2f_a/a$ from the cusp alone is repulsive, and a negative $\zeta$ adds to that repulsion.

\emph{Dependence on the throat radius.} The exact criterion at each fixed throat is that the s-wave is unstable precisely when $\zeta>\zeta_0^{\rm crit}(A)$. Numerically, the s-wave threshold vanishes as $A\downarrow2$, approaches $1/4$ from above as $A\to\infty$, and has a sampled maximum $\zeta_{\max}^{\rm(num)}\simeq0.31068047$ near $A\simeq2.485949$. The numerical threshold curve gives the following regimes: for $0<\zeta\leq1/4$, one unstable interval $2<A<A_1(\zeta)$ (with $A_1(1/4)\simeq2.057$); for $1/4<\zeta<\zeta_{\max}^{\rm(num)}$, two unstable intervals $2<A<A_1(\zeta)$ and $A>A_2(\zeta)$ separated by a stability window (for $\zeta=0.3$, approximately $2.216\lesssim A\lesssim3.192$). These crossing counts and the assertion of a single sampled maximum are numerical findings, not consequences of an analytic unimodality proof. For couplings above the sampled maximum, the s-wave is unstable throughout the scanned range of throat radii; a universal all-$A$ statement would require a proof that the sampled maximum is the global maximum.

\emph{Conformal coupling.} For $\zeta=1/6$, the conformal value in four dimensions \cite{BirrellDavies1982}, numerical evaluation of Eq.~\eqref{eq:6:6} gives the s-wave crossing at $A_{\rm conf}\simeq2.00529306$; the $\ell=1$ and $\ell=2$ thresholds cross $1/6$ at $A\simeq2.00070079$ and $A\simeq2.00025730$. At the s-wave crossing itself there is a zero-energy threshold state but no negative eigenvalue. The numerical threshold curve indicates a conformal instability for $2<A<A_{\rm conf}$ and stability for larger sampled throat radii. The exact, non-numerical statement is always the criterion $1/6>\zeta_0^{\rm crit}(A)$; the claim that there is no additional crossing at larger $A$ is based on the numerical scan rather than an analytic uniqueness proof. The numerical values quoted in this subsection are summarized in Eqs.~(S50) and (S51) of the SM. The distributional curvature enters even in this case, because the background is not conformally flat and $R$ does not vanish at the shell.
\par}

\section{Finite-energy matching and time evolution}\label{sec:8}

The spectral theorem fixes the number of unstable modes but does not, in general, give their finite-energy eigenvalues in closed form. We therefore formulate the decaying half-line boundary-value problem and use its throat matching condition to determine the growth rate, before relating the resulting spectrum to time evolution.

For a negative eigenvalue write $E=-{\kappa }^{2}$ with $\kappa >0$. The
right-exterior solution is fixed by decay at infinity and obeys
\begin{equation}
\begin{aligned}
 -u_{\ell,\kappa}''(x)+V_\ell^{\rm bulk}(x)u_{\ell,\kappa}(x)
 &=-\kappa^2u_{\ell,\kappa}(x),\\
 u_{\ell,\kappa}(x)&\to0\quad(x\to+\infty).
 \end{aligned}
 \label{eq:8:1}
\end{equation}
Even parity reduces the throat condition to
\begin{equation}
 2\frac{u_{\ell,\kappa}'(0^+)}{u_{\ell,\kappa}(0)}
 =\frac{2f_a}{a}-2\zeta S_a.
 \label{eq:8:2}
\end{equation}
These equations define the exact finite-energy matching problem. At
$\kappa =0$ it reduces to the zero-frequency threshold condition;
for $\kappa >0$ it is evaluated numerically. The dimensionless Riccati
formulation, asymptotic initialization, root-finding prescription, and
independent second-order implementation define the numerical procedure
used below. They are written out in Eqs.~(S41)--(S45) of the SM. The decaying solution is initialized at a finite outer boundary $X$ with the asymptotic logarithmic derivative $-\kappa-V_\ell^{\rm bulk}(X)/(2\kappa)$, and the Riccati equation for $u'/u$ is integrated inward to the throat. The SM also gives the unrounded roots, the comparison with a direct second-order integration, and a self-contained Python listing. Because the decay length $1/\kappa$ diverges as $\zeta\downarrow\zeta_\ell^{\rm crit}$, couplings closer to threshold than those in Table~\ref{tab:growth} require correspondingly larger outer boundaries.

The time-domain evolution is governed by
\begin{equation}
 \partial_t^2\psi_\ell+H_\ell\psi_\ell=0.
 \label{eq:8:3}
\end{equation}
A negative eigenvalue $E=-{\kappa }^{2}$ produces a growing branch
${e}^{\kappa t}$ with rate
\begin{equation}
 \Gamma_\ell=\kappa=\sqrt{-E}.
 \label{eq:8:4}
\end{equation}
{
For general initial data the growth is controlled by the projection onto the bound state. Let $u_{\ell,\kappa}$ be the normalized even eigenfunction and $P$ the orthogonal projection onto it. The solution of Eq.~\eqref{eq:8:3} splits as
\begin{equation}
\begin{split}
\psi_\ell(t)&=\bigl(c_+e^{\kappa t}+c_-e^{-\kappa t}\bigr)u_{\ell,\kappa}
 +(1-P)\psi_\ell(t),\\
 c_\pm&=\frac{\kappa\langle u_{\ell,\kappa},\psi_\ell(0)\rangle
 \pm\langle u_{\ell,\kappa},\partial_t\psi_\ell(0)\rangle}{2\kappa},
 \label{eq:8:5}   
\end{split}
\end{equation}
where $(1-P)\psi_\ell$ evolves under the nonnegative part of $H_\ell$ and does not grow exponentially. The field $\Phi$ therefore grows as $e^{\Gamma_\ell t}$ for every initial datum with $c_+\neq0$, which is the generic case; data with $c_+=0$ form a set of codimension one. When several sectors are unstable, the late-time growth of $\Phi$ is set by the largest $\Gamma_\ell$ among the sectors present in the data. Exactly at threshold there is no exponential growth. For $\ell\geq1$, however, the square-integrable zero-energy state gives the static solution $u_{\ell,0}$ and the linearly growing solution $t\,u_{\ell,0}$ of Eq.~\eqref{eq:8:3}. For orientation, the e-folding times $1/\Gamma_\ell$ in Table~\ref{tab:growth} range from about $26M$ ($\ell=0$, $\zeta/\zeta_0^{\rm crit}=1.1$) to about $1.7M$ ($\ell=2$, $\zeta/\zeta_2^{\rm crit}=1.5$).
\par}
This is a linear test-field instability on a prescribed background,
not a quasinormal-mode statement or a conclusion about the shell's
mechanical stability. The distinction from radiative quasinormal-mode
problems is standard \cite{ChandrasekharDetweiler1975,
BertiCardosoStarinets2009}; shell dynamics instead requires a
surface-stress prescription and a separate junction-condition
perturbation analysis \cite{PoissonVisser1995,EiroaSimeone2007,
Eiroa2008,Amirabi2019,RippentropBeraIshak2025}.

For the numerical benchmark, we take $A=a/M=3$ and
$\ell=0,1,2$, with $\zeta/\zeta_\ell^{\rm crit}=1.1$ and $1.5$.
The resulting dimensionless growth rates are reported below. The last
column is the maximum change in $\kappa M$ among the outer boundaries
$X/M=80,120,200$. This is an endpoint-sensitivity diagnostic,
not a rigorous total error bound.

\begin{table}[!htbp]
\caption{Finite-energy instability benchmark at $a/M=3$. The coupling
is given as a multiple of the exact threshold in the corresponding
angular sector. The reported $\kappa M$ values solve the decaying
half-line equation with the throat matching condition.}
\label{tab:growth}
\begin{ruledtabular}
\begin{tabular}{cccc}
$\ell$ & $\zeta/\zeta_\ell^{\rm crit}$ & $\kappa M$ & outer-boundary drift\\
\hline
0 & 1.1 & 0.0384703 & $3.3\times10^{-8}$\\
0 & 1.5 & 0.145321 & $2.6\times10^{-13}$\\
1 & 1.1 & 0.144528 & $1.8\times10^{-13}$\\
1 & 1.5 & 0.378547 & $7.5\times10^{-14}$\\
2 & 1.1 & 0.238140 & $2.8\times10^{-14}$\\
2 & 1.5 & 0.599905 & $7.3\times10^{-15}$
\end{tabular}
\end{ruledtabular}
\end{table}

\begin{figure*}[t]
  \centering
  \includegraphics[width=0.90\textwidth]{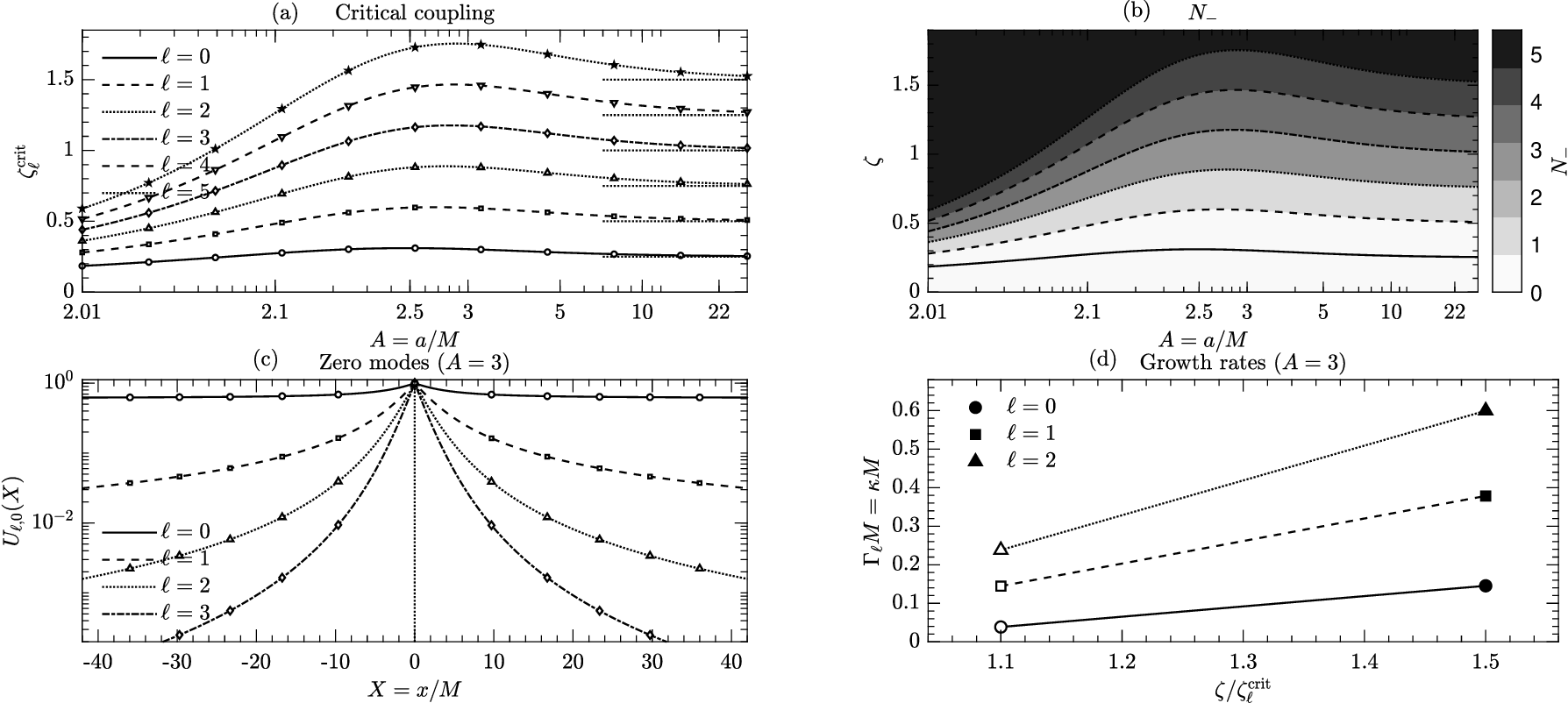}
  \caption{Four-panel summary of the threshold structure and finite-energy instability. (a) Critical coupling $\zeta_{\ell}^{\rm crit}$ versus $A=a/M$, calculated from Eq.~\eqref{eq:6:6}. (b) Number ${N}_{-}$ of unstable angular sectors among $\ell=0,\ldots,5$; a sector is unstable for $\zeta>\zeta_{\ell}^{\rm crit}$, as established by the negative-spectrum theorem. (c) Reflection-symmetric zero-energy profiles $U_{\ell,0}=u_{\ell,0}(r)/u_{\ell,0}(a)$ at $A=3$, constructed from Eq.~\eqref{eq:6:4} using the signed coordinate in Eq.~\eqref{eq:2:7}. (d) Dimensionless growth rates $\Gamma_{\ell}M=\kappa M$ at $A=3$, obtained from the matching problem in Eqs.~\eqref{eq:8:1}--\eqref{eq:8:4}; the markers show the benchmark values in Table~\ref{tab:growth}.}
  \label{fig:1}
\end{figure*}

The finite-energy growth rates obtained from the matching problem in Eqs.~\eqref{eq:8:1}--\eqref{eq:8:4} are represented in Fig.~\ref{fig:1}(d), which displays the six benchmark values listed in Table~\ref{tab:growth}.

\section{Nonlinear saturation and scalarization}\label{sec:nl}

{
The linear analysis fixes the onset of the instability but not its nonlinear endpoint. We therefore add a repulsive quartic self-interaction and investigate the s-wave evolution, which is the first angular sector to become unstable by Eq.~\eqref{eq:7:6}. The finite-domain evolutions reported below indicate saturation toward static profiles. The near-threshold projection predicts a square-root scaling under an explicit weighted-matching assumption; the available finite-box static data do not yet establish that scaling as a converged continuum result.

\subsection{Model and conserved energy}

We supplement Eq.~\eqref{eq:4:1} with a self-interaction,
\begin{equation}
 (\Box-\zeta R)\Phi=\lambda\,\Phi^{3},\qquad \lambda>0,
 \label{eq:nl:1}
\end{equation}
which follows from the potential $\lambda\Phi^4/4$. For $\Phi=\psi(t,x)/r(x)$ the same steps that lead to Eq.~\eqref{eq:4:5} give, for $\ell=0$,
\begin{equation}
 \partial_t^2\psi=\partial_x^2\psi-V_0^{\rm bulk}\psi-g_\zeta\,\delta(x)\,\psi-\lambda\,\frac{f}{r^{2}}\,\psi^{3},
 \label{eq:nl:2}
\end{equation}
with $V_0^{\rm bulk}=2Mf/r^3$ and $g_\zeta$ given by Eq.~\eqref{eq:4:8}. The nonlinear term is regular at the shell, so the matching condition~\eqref{eq:5:1} is unchanged. The conserved energy is
\begin{equation}
\begin{aligned}
 E[\psi]={}&\frac12\int_{\mathbb R}\left(\psi_t^2+\psi_x^2+V_0^{\rm bulk}\psi^2\right)dx
 +\frac12 g_\zeta\psi(0)^2\\
 &+\frac{\lambda}{4}\int_{\mathbb R}\frac{f}{r^2}\,\psi^4\,dx.
\end{aligned}
\label{eq:nl:3}
\end{equation}
which is bounded from below for $\lambda>0$, so the unstable direction of Sec.~\ref{sec:7} is stabilized at finite amplitude. Static solutions are stationary points of $E$: they solve $\psi_{xx}=V_0^{\rm bulk}\psi+\lambda f\psi^3/r^2$ for $x\neq0$, with $\psi'(0^+)=\tfrac12 g_\zeta\psi(0)$ for even data. For a nontrivial positive solution that decays at infinity, boundedness alone is not the appropriate asymptotic characterization. At large $x\sim r$, the s-wave equation becomes
\begin{equation}
{\begin{aligned}
\psi_{xx}={}&
\frac{\lambda\psi^3}{x^2}
+\mathcal{O}\left(\frac{M\psi}{x^3}\right)\\
&+\mathcal{O}\left(
\frac{\lambda M\psi^3\ln(x/M)}{x^3}
\right).
\end{aligned}}
\end{equation}
With $t=\ln(x/r_*)$, its leading form is $\psi_{tt}-\psi_t=\lambda\psi^3$. The positive slowly varying branch therefore has the logarithmic tail
\begin{equation}
 \begin{aligned}
 \psi(x)&\sim[2\lambda\ln(x/r_*)]^{-1/2},\\
 \Phi(x)&\sim[2\lambda r^2\ln(r/r_*)]^{-1/2},\qquad x\to\infty.
 \end{aligned}
 \label{eq:nl:asymptotic}
\end{equation}
Here $r_*$ is an integration scale fixed by matching to the interior solution. Thus $\psi$ tends to zero logarithmically rather than to a nonzero constant. Differentiating the leading asymptotic form gives
\begin{equation}
 \begin{aligned}
 \psi_x(X)&\simeq-\frac{\lambda\psi(X)^3}{X},\\
 \text{relative corrections}&=O\!\left(\frac{1}{\ln(X/r_*)}\right)
 +O\!\left(\frac{M}{X}\right).
 \end{aligned}
\end{equation}
The corresponding derivation and finite-radius implementation are supplied in the SM.

\subsection{Numerical method and linear benchmark}

Equation~\eqref{eq:nl:2} is integrated with an explicit second-order leapfrog scheme on a uniform grid in the tortoise coordinate with a node at $x=0$, where the delta function is represented by $g_\zeta/\Delta x$. We take $M=1$, $\Delta x=0.05M$, $\Delta t=0.4\,\Delta x$, and a domain $|x|\le T+150M$, so that no boundary reflection reaches the throat during the run. The initial data are even, $\psi(0,x)=\psi_0\,e^{-x^2/32M^2}$ and $\psi_t(0,x)=0$, with $\psi_0=1$ in the linear runs and $\psi_0=10^{-3}$ in the nonlinear ones ($0.02$ for $\zeta/\zeta_0^{\rm crit}=1.1$, to shorten the run). For the static solutions reported in the original finite-box calculation, the radial equation was integrated outwards from the throat with the matching condition and the approximate Neumann condition $\psi_x(X)=0$ was imposed by shooting on $\psi(0)$. That condition is not the asymptotic boundary condition of the nonlinear equation: the logarithmic tail instead gives $\psi_x(X)\simeq-\lambda\psi(X)^3/X$. The quoted change below $2\times10^{-4}$ when $X$ is increased from $3\times10^3M$ to $3\times10^4M$ measures convergence of the Neumann-truncated problem only. Accordingly, the numerical static amplitudes and their near-threshold fit must be regenerated with the asymptotic Robin condition before they are treated as precision continuum results. The SM contains the complete linear-matching, time-evolution, static-shooting, finite-box stability, and smooth-shell implementations, together with the numerical data and the plotting implementation. For the centered spatial Laplacian and the point interaction represented at the throat node, a conservative sufficient leapfrog stability check is
\begin{equation}
 \Delta t^2\left[\frac{4}{\Delta x^2}
 +\|V_0^{\rm bulk}\|_\infty
 +3\lambda\left\|\frac{f\psi^2}{r^2}\right\|_\infty
 +\frac{|g_\zeta|}{\Delta x}\right]<4.
\end{equation}
For the reported $\lambda=1$ runs, $A=3$, $\Delta x/M=0.05$, $\Delta t/M=0.02$, and $\psi(0)\leq2.017$, the left-hand side is below approximately $0.65$ using the maximum coefficient values in the stated domain. The grid-refinement comparison remains the numerical convergence test rather than a substitute for the continuum analysis.

As a first test, we set $\lambda=0$ and compare the late-time growth rate of $\psi(0,t)$ with the eigenvalue $\kappa$ of Table~\ref{tab:growth}. Table~\ref{tab:nl-linear} shows agreement to better than $5\times10^{-4}$ in all six benchmark cases, and the rate converges with $\Delta x$ (for $\ell=0$, $\zeta/\zeta_0^{\rm crit}=1.5$, we obtain $\kappa M=0.145304,\,0.145316,\,0.145319$ for $\Delta x/M=0.1,\,0.05,\,0.025$, against $0.145321$ from the matching problem). Below threshold the field decays: for $\zeta/\zeta_\ell^{\rm crit}=0.9$ and $0.98$ ($\ell=0$) and $0.9$ ($\ell=1$) the fitted late-time rate is negative. This is an independent time-domain confirmation of Theorem~\ref{thm:negative-spectrum} and of the numbers in Table~\ref{tab:growth}; it is shown in Fig.~\ref{fig:2}(a).

\begin{table}[!htbp]

\caption{Growth rate from direct time evolution of Eq.~\eqref{eq:nl:2} with $\lambda=0$ at $a/M=3$, compared with the eigenvalue $\kappa M$ of Table~\ref{tab:growth}.}
\label{tab:nl-linear}
\begin{ruledtabular}
\begin{tabular}{ccccc}
$\ell$ & $\zeta/\zeta_\ell^{\rm crit}$ & $\kappa M$ (evolution) & $\kappa M$ (matching) & rel.\ diff.\\
\hline
0 & 1.1 & 0.038468 & 0.038470 & $6\times10^{-5}$\\
0 & 1.5 & 0.145317 & 0.145321 & $3\times10^{-5}$\\
1 & 1.1 & 0.144502 & 0.144528 & $2\times10^{-4}$\\
1 & 1.5 & 0.378500 & 0.378547 & $1\times10^{-4}$\\
2 & 1.1 & 0.238028 & 0.238140 & $5\times10^{-4}$\\
2 & 1.5 & 0.599714 & 0.599905 & $3\times10^{-4}$
\end{tabular}
\end{ruledtabular}
\end{table}

\subsection{Saturation}

With $\lambda=1$ and a small initial perturbation, the reported finite-domain evolutions first exhibit the linear growth rate and then approach a time-independent profile; the residual oscillation at late times is below $10^{-4}$ in $\psi(0)$ (Fig.~\ref{fig:2}b). The resulting throat amplitudes agree with the static solutions obtained using the finite-box Neumann shooting condition (Table~\ref{tab:nl-sat}). These calculations provide evidence for saturation in the simulated spherical sector, but the static values are provisional until the far-field Robin condition derived above is implemented. The rescaling of Eq.~\eqref{eq:nl:2} shows that the amplitude scale varies as $\lambda^{-1/2}$.

\begin{table}[!htbp]

\caption{Finite-domain s-wave saturation values at $a/M=3$, $\lambda=1$. The static column uses the Neumann outer condition $\psi_x(X)=0$ and is therefore provisional pending recomputation with the asymptotic Robin condition (see Sec.~\ref{sec:nl}).}
\label{tab:nl-sat}
\begin{ruledtabular}
\begin{tabular}{ccc}
$\zeta/\zeta_0^{\rm crit}$ & $\psi(0)$ (evolution) & $\psi(0)$ (static)\\
\hline
1.1 & 0.43696 & 0.43669\\
1.5 & 1.20497 & 1.20502\\
2.0 & 2.01634 & 2.01662
\end{tabular}
\end{ruledtabular}
\end{table}

\subsection{Near-threshold projection and amplitude scaling}

A near-threshold square-root law can be obtained by a matched projection onto the zero-energy s-wave resonance. Let $\delta\zeta=\zeta-\zeta_0^{\rm crit}>0$, let $u_0=u_{0,0}$ be the positive threshold solution, and let $w(x)=f/r^2$. The static equation can be written in distributional form as
\begin{equation}
 \left(H_{0,\zeta_0^{\rm crit}}-2S_a\delta\zeta\,\delta(x)\right)\psi
 +\lambda w(x)\psi^3=0.
 \label{eq:nl:projection}
\end{equation}
Multiplication by $u_0$ and integration over the full line gives
\begin{equation}
 2S_a\delta\zeta\,u_0(0)\psi(0)
 =\lambda\int_{\mathbb R}w(x)u_0(x)\psi(x)^3\,dx,
 \label{eq:nl:solvability}
\end{equation}
provided the boundary Wronskian vanishes. This is consistent with the logarithmic tail in Eq.~\eqref{eq:nl:asymptotic}: $u_0$ tends to a finite constant, while $\psi_x=O([x\ln^{3/2}x]^{-1})$, so the boundary term vanishes. The weighted integral is finite because $w\sim x^{-2}$. If the interior solution has the matched expansion $\psi(x)=A u_0(x)+o(A)$ on fixed compact intervals and the weighted cubic integral obeys $\int w u_0\psi^3\,dx=A^3\mathcal I+o(A^3)$, where
\begin{equation}
 \mathcal I=\int_{\mathbb R}\frac{f}{r^2}u_0^4\,dx
 =2\int_a^\infty\frac{u_0^4}{r^2}\,dr<\infty,
 \label{eq:nl:I}
\end{equation}
then Eq.~\eqref{eq:nl:solvability} yields
\begin{equation}
 \psi(0)^2=
 \frac{2S_a u_0(0)^4}{\lambda\mathcal I}
 (\zeta-\zeta_0^{\rm crit})+o(\zeta-\zeta_0^{\rm crit}).
 \label{eq:nl:5}
\end{equation}
Thus the square-root exponent follows at leading order if the stated weighted matching limit holds. The logarithmic far-field tail does not make $\mathcal I$ divergent, but establishing the required uniform matching limit is a separate asymptotic-analysis task; we therefore regard Eq.~\eqref{eq:nl:5} as a controlled leading-order projection prediction supported by the reported near-threshold data, not as a complete global bifurcation theorem. For $a/M=3$ the coefficient evaluated with the threshold profile is $1.621/\lambda$ in the normalization used here. The previously reported finite-box values and log--log fit were obtained with the Neumann truncation described above and must be re-evaluated with the Robin tail condition before their numerical exponent and prefactor are quoted as converged continuum results.
The structure is the one of matter-induced scalarization, in which a coupling above a threshold destabilizes the trivial solution and a nonlinear term selects a scalarized branch \cite{DamourEspositoFarese1993,Silva2018,Doneva2018,Antoniou2018}. Here the role of the source is played by the trace of the shell stress tensor through $S_a$, Eq.~\eqref{eq:3:8}.

\begin{figure*}[t]
  \centering
  \includegraphics[width=0.98\textwidth]{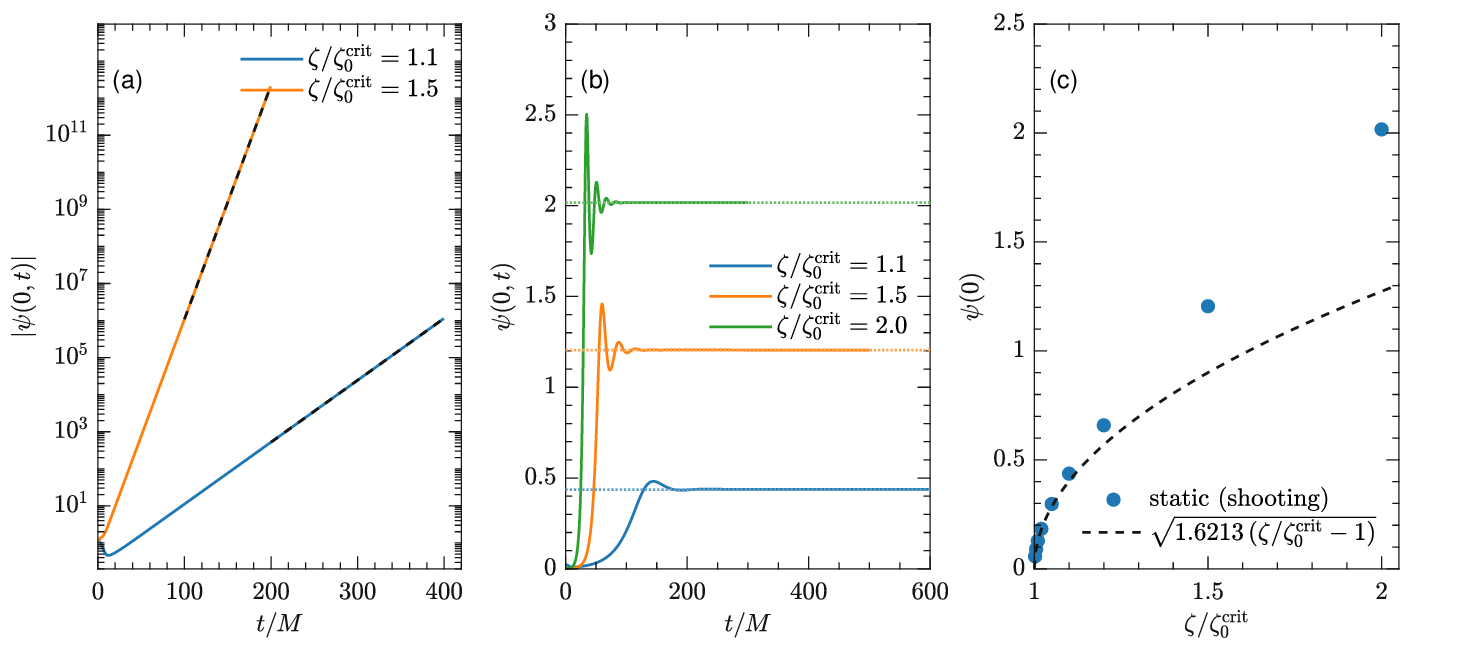}
  \caption{Time evolution of the s-wave at $a/M=3$. (a) Linear case, $\lambda=0$: $|\psi(0,t)|$ for $\zeta/\zeta_0^{\rm crit}=1.1$ and $1.5$; dashed lines are $e^{\kappa t}$ with $\kappa$ from Table~\ref{tab:growth}. (b) Nonlinear case, $\lambda=1$: $\psi(0,t)$ for $\zeta/\zeta_0^{\rm crit}=1.1,\,1.5,\,2.0$; dotted lines are the static solutions obtained by shooting (Table~\ref{tab:nl-sat}). (c) Finite-box static $\psi(0)$ versus $\zeta/\zeta_0^{\rm crit}$ (points) and the conditional leading-order projection law, Eq.~\eqref{eq:nl:5} (dashed). The static points use a Neumann outer truncation and are provisional pending the Robin-boundary recomputation; the dashed projection is shown only near threshold.}
  \label{fig:2}
\end{figure*}

\subsection{Linear stability of the scalarized state}

Any positive static scalarized solution with the logarithmic decay in Eq.~\eqref{eq:nl:asymptotic} is linearly stable against exponentially growing test-field perturbations of every angular momentum. Let $\psi_s$ be such a static solution for $\lambda>0$ and $\zeta>\zeta_0^{\rm crit}$, and write $\Phi=\psi_s/r+\delta\psi_\ell(t,x)\,Y_{\ell m}/r$. Linearizing Eq.~\eqref{eq:nl:1} gives $\partial_t^2\delta\psi_\ell=-\mathcal H_\ell\,\delta\psi_\ell$ with
\begin{equation}
 \mathcal H_\ell=-\frac{d^2}{dx^2}+V_\ell^{\rm bulk}+\frac{3\lambda f}{r^{2}}\,\psi_s^{2}+g_\zeta\,\delta(x),
 \label{eq:nl:6}
\end{equation}
so a growing mode exists only if $\mathcal H_\ell$ has a negative eigenvalue.

\par\medskip
\noindent\textbf{Proposition.} For every $\ell\ge0$, $\mathcal H_\ell$ has no negative spectrum.

\emph{Proof.} (i) $\psi_s>0$. Take $\psi_s(0)>0$. If $\psi_s$ vanished at some $x_*>0$ with $\psi_s'(x_*)<0$, then beyond it $\psi_s<0$ and $\psi_s''=\psi_s\,(V_0^{\rm bulk}+\lambda f\psi_s^2/r^2)<0$, so $\psi_s'$ would keep decreasing and could not approach the derivative of the decaying logarithmic tail, which tends to zero, contradicting the assumed positive decaying asymptotic branch. A zero with zero derivative would force the solution to vanish identically by uniqueness. (ii) The static equation and the matching condition give $\mathcal H_0\psi_s=2\lambda f\psi_s^3/r^2>0$ in the sense of distributions, because the delta terms cancel. (iii) For $\varphi=\psi_s v$ with $\varphi$ compactly supported, the ground-state transform gives
\begin{equation}
 \langle\varphi,\mathcal H_0\varphi\rangle=\int_{\mathbb R}\psi_s^2|v'|^2dx+2\lambda\int_{\mathbb R}\frac{f}{r^2}\,\psi_s^2\varphi^2\,dx>0,
\end{equation}
and the form extends to $H^1(\mathbb R)$ by density and continuity of the trace. (iv) Since $\mathcal H_\ell-\mathcal H_0=\ell(\ell+1)f/r^2\ge0$, the form of $\mathcal H_\ell$ is positive for every $\ell$. $\square$

This is the same positive-supersolution argument as in Sec.~\ref{sec:7}. As a numerical check, we diagonalized $\mathcal H_\ell$ on the grid of Sec.~\ref{sec:nl} with Dirichlet conditions at $|x|=150M$ ($A=3$, $\lambda=1$, $\zeta/\zeta_0^{\rm crit}=1.1,\,1.5,\,2.0$, $\ell=0,\dots,3$). All eigenvalues are positive, the smallest being of order $10^{-3}M^{-2}$ and set by the box size, and none is negative. With $\lambda=0$ (no scalarization) the same code returns $\ell=0$ eigenvalues $-0.00148$ and $-0.02112$ for $\zeta/\zeta_0^{\rm crit}=1.1$ and $1.5$, that is $\kappa M=0.0385$ and $0.1453$, as in Table~\ref{tab:growth}, and a negative $\ell=1$ eigenvalue appears at $\zeta/\zeta_0^{\rm crit}=2.0$, where $\zeta>\zeta_1^{\rm crit}$.

The results of this section are for a test field with a fixed quartic coupling on the prescribed background; they do not include backreaction on the geometry or on the shell. The nonlinear evolution is restricted to the spherically symmetric sector, and the stability of the scalarized state against nonspherical perturbations is established at the linear level only.
}

\section{Conclusions}\label{sec:10}

We have established an exact spectral classification for a massless,
nonminimally coupled test scalar on a reflection-symmetric Schwarzschild
thin-shell wormhole with throat radius $a>2M$. The reduced radial operator contains two distinct throat-supported contributions: the cusp of the areal-radius function and the
distributional Ricci scalar. Retaining both terms is essential for the
correct matching condition.

The exact zero-energy solution determines the angular-sector threshold.
The principal result is stronger than an onset condition: the spectral
analysis establishes that, for every fixed
integer $\ell\geq0$, there is no negative radial eigenvalue at or below
the critical coupling and exactly one above it. At equality, the
$\ell=0$ solution is a bounded, non-square-integrable zero-energy
resonance, whereas every $\ell\geq1$ threshold solution is square
integrable and is a genuine zero-energy eigenfunction. Above threshold,
the unique negative radial eigenvalue lies in the even sector and has
the usual angular degeneracy $2\ell+1$.

A negative eigenvalue generates an exponentially growing test-field
mode, with growth rate determined by the finite-energy matching problem
in Sec.~\ref{sec:8}. The numerical benchmarks show this growth
and are independently reproducible from the stated numerical
matching prescription. They support the finite-energy matching
calculation but are not ingredients in the proof of the analytical
threshold theorem.

The thresholds increase strictly with $\ell$, so $\zeta_0^{\rm crit}(A)$ alone decides whether the full field has a growing mode. For given $\zeta$ and $a$ the unstable sectors are $\ell=0,\ldots,L-1$, and the number of growing modes, $L^2$, is finite. The coupling enters the shell term through the trace $2p-\sigma$ of the Israel surface stresses, which is positive for the static Schwarzschild thin-shell wormhole. As a result, minimally coupled and negatively coupled fields are stable on every such wormhole. The conformal-coupling crossing and the nonmonotonic throat-radius regimes are numerically characterized in Sec.~\ref{sec:7a}; their exact criterion is the comparison of $\zeta$ with the Legendre-function threshold, rather than an assumed global unimodality result.

With a positive quartic self-interaction, the reported s-wave time evolutions exhibit saturation toward finite-domain static profiles. The nonlinear static equation has the logarithmically modified far-field behavior of Eq.~\eqref{eq:nl:asymptotic}. A matched near-threshold projection predicts the square-root amplitude law in Eq.~\eqref{eq:nl:5}, conditional on the weighted matching limit stated there; the existing finite-box static amplitudes must be recomputed with the asymptotic Robin condition before their numerical exponent and coefficient are treated as converged. For any positive scalarized solution satisfying the stated asymptotic conditions, the positive-supersolution argument excludes linearly growing modes in all angular sectors.

However, our analysis is restricted to a test field on a prescribed
static background. The analysis does not establish radial or
nonspherical stability of the shell material, include scalar
backreaction, or determine the stability of the coupled
gravitational--matter system. Those questions require a dynamical
surface-stress model and a separate perturbation analysis of the
junction conditions. The nonlinear stability of the scalarized state against nonspherical perturbations was not examined. Within the stated model, however, the
distributional radial operator, its self-adjoint realization, the
exact sector-dependent threshold, the threshold-state classification,
and the complete count of negative radial eigenvalues are determined
analytically.

\begin{acknowledgments}
C.F. acknowledges the Conselho Nacional de Desenvolvimento Cient\'{\i}fico e Tecnol\'ogico (CNPq) for a Research Productivity Fellowship (PQ 1A, Process No.~311781/2021-7).
\end{acknowledgments}

\section*{Data and code availability}
Analytical derivations, numerical methods, benchmark data, and complete numerical and plotting implementations are provided as consecutive, self-contained listings in the SM. 

\end{document}